\makeatletter
\def\input@path{{./lpr-template/}}
\makeatother
\PassOptionsToPackage{sort&compress}{NJDnatbib}
\documentclass[ASNA,twocolumn]{USG}
\usepackage{placeins}
\graphicspath{{./images/}}
\providecommand{\degree}{\circ}
\renewcommand{\thetable}{\Roman{table}}
\makeatletter
\renewcommand\section{\@startsection{section}{1}{\z@}{-18pt plus -2pt minus -2pt}{8pt}{\fontsize{10}{12}\selectfont\bfseries}}
\renewcommand\subsection{\@startsection{subsection}{2}{\z@}{-12pt plus -2pt minus -2pt}{6pt}{\fontsize{10}{12}\selectfont\bfseries}}
\def\head@headings@def#1{\vbox{\hsize\textwidth
  \vskip3.5mm\hrule width\textwidth height.5\@p@t
  \kern5\@p@t
  \hbox to\textwidth{#1\dummyalphabet}}}
\def\oddfoot@titlepage@info{\head@headings@def{\pagenumfont\textit{\@journal}\hfill\thepagedef}}
\let\evenfoot@titlepage@info\oddfoot@titlepage@info
\def\oddhead@headings@info{\head@headings@def{\pagenumfont\textit{\@journal}\hfill\thepagedef}}
\def\evenhead@headings@info{\head@headings@def{\pagenumfont\thepagedef\hfill\textit{\@journal}}}
\def\oddhead@titlepage@info{}
\def\evenhead@titlepage@info{}
\makeatother
\articletype{RESEARCH ARTICLE}
\journal{Laser \& Photonics Reviews}
\copyyear{2026}
\startpage{1}
\articledoi{}
\historydates{}
\begin{document}
\title{Universal all-optical programmable gate array through integrated phase change material}
\transtitle{Universal all-optical programmable gate array through integrated phase change material}
\author[1]{Xishang Shi}
\author[1]{Feng Wang}
\author[1]{Yunhao Yao}
\author[1]{Shenghang Zhou}
\author[1]{Yulin Deng}
\author[1]{Xing Yu}
\author[1]{Yalin Zhang}
\author[1]{Furao Wang}
\author[1]{Yuanyuan Chen}
\author[1,2]{Qian Chen}
\author[1]{Xiubao Sui}
\authormark{SHI \textsc{et al.}}
\titlemark{Universal all-optical programmable gate array through integrated phase change material}
\address[1]{School of Electronic and Optical Engineering, Nanjing University of Science and Technology, Nanjing 210094, China}
\address[2]{School of Information and Communication Engineering, North University of China, Taiyuan 030051, China}
\corres{Yuanyuan Chen (\email{yuanyuanchen@njust.edu.cn}) ~|~ Xiubao Sui (\email{suixb@njust.edu.cn})}
\abstract[ABSTRACT]{Since electronic FPGA inherently suffers from severe hardware bottlenecks that hinder their capacity to sustain the exponential data growth in artificial intelligence, optically programmable gate array (OPGA) has emerged to shatter these performance limits by leveraging photons . However, universal OPGA implementation remains constrained by weak light-matter interactions. Here, we numerically investigate all-optical logic gates and an inverting signal-restoration circuit using the phase change material vanadium dioxide (VO$_2$). By optimizing a Si-VO$_2$ hybrid directional coupler, we examine how control-light-induced heating can enable the insulator-metal transition of VO$_2$, thereby modulating signal propagation for all-optical logic computing. To explore output-level restoration relevant to future cascaded operation, this hybrid structure is also employed in an auxiliary-light-driven circuit that combines logic inversion with output-level restoration. These results provide a feasible approach to mitigate the challenges of light-matter interactions, holding great promise for advancing phase-change photonics in optical computing and integrated sensing-computing systems.}
\maketitle

\section{Introduction}

Driven by the exponential growth of massive data and artificial intelligence, reconfigurable computing paradigms, exemplified by FPGA, have been widely deployed to accelerate data-intensive applications, including real-time stream computing, large-scale graph processing and deep learning inference \cite{kuon2008fpga,monmasson2007fpga}. However, traditional electronic chips have encountered a severe stagnation in computing power scaling, a bottleneck exacerbated by the escalating thermal wall induced by Joule heating \cite{chung2011coram,shang2002dynamic}. Furthermore, their inherent structural characteristics render them highly susceptible to electromagnetic interference and radiation anomalies. To bypass these intrinsic physical boundaries of electronic transport, shifting the computing paradigm from electronics to photonics has emerged as an inevitable trajectory. Leveraging photons, which possess neither mass nor charge, optical computing architecture offers unique physical properties such as ultra-high bandwidth, near-zero Joule heating, and electromagnetic immunity \cite{bogaerts2020programmable,shastri2021photonics,atabaki2018integrating}. Consequently, OPGA provides a promising alternative route toward next-generation photonic chips, boasting extraordinary processing capacity, ultra-low power consumption, and deterministic low latency \cite{mumbru2000optically}. 

While optoelectronic fusion has established itself as the mainstream trajectory for next-generation computing, it introduces a critical architectural trade-off due to the repetitive conversions between optical and electronic signals (O/E and E/O conversions) \cite{he2024chip,deng2024chip}. In typical hybrid systems, data must be continuously translated at the interfaces of photonic interconnects and CMOS logic blocks, wherein the latency and power overhead incurred by these frequent signal transformations dilute the intrinsic high-speed and low-energy advantages of the optical domain, presenting a formidable bottleneck for hardware acceleration. Processing data within the photonic domain offers a route to reducing these conversion overheads, allowing data streams to propagate, modulate, and interact as light waves \cite{alimi2021review,chen2013osa,cheng2018recent}. However, existing all-optical integrated chips are largely restricted to matrix operations, rendering them suitable only for specialized workloads like machine learning \cite{ashtiani2022chip,zhou2022photonic,xu2024large,ahmed2025universal,bandyopadhyay2024single} and all-optical equalization \cite{van2026real,benshan2026all}. The feasible architecture of universal all-optical programmable gate array remains relatively unexplored.

\begin{figure*}[t]
\centering
\includegraphics[width=\linewidth]{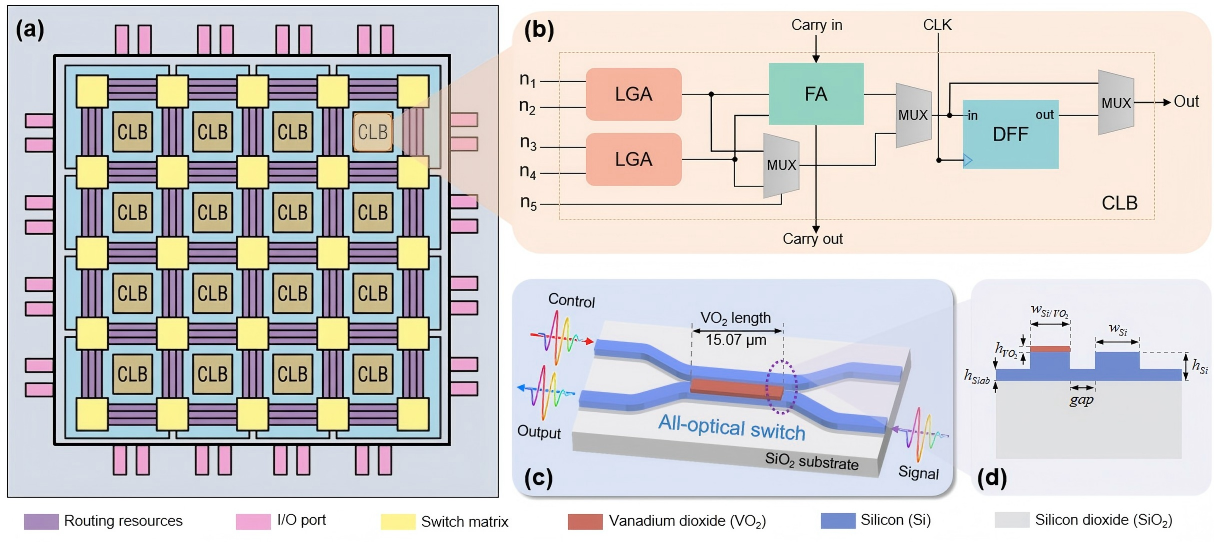}

\caption{schematic of universal OPGA. (a) All-optical programmable gate array that is analogous to the electronic FPGA. (b) Each configurable logic block (CLB) is composed of logic gate array (LGA), multiplexer (MUX), full adder (FA), D flip-flop (DFF) and clock (CLK). (c) Si-VO$_2$ hybrid directional coupler is used to realize the all-optical switch, where its cross-sectional view is demonstrated in (d).}
\label{figure_1}
\end{figure*}
Unlike electrons that interact strongly through Coulomb forces, photons possess no charge and exhibit inherently weak mutual interactions in conventional materials. Designing fundamental logic operations entirely in the optical domain typically demands high-intensity optical pumps to trigger strong nonlinear optical effects \cite{cheng2018device,wei2011cascaded,ge2026all}. Up to now, many researches work only focus on the implementation of an individual or a scarce number of optical logic gates by using various methods such as spatial encoding of light field, semiconductor optical amplifiers, highly nonlinear fiber, microscale and nanoscale waveguides, and photonic crystal structures. The cascadability is a critical issue and a demonstration of individual logic gates without interconnections is inadequate. While nanophotonic plasmon networks and diffractive networks have been reported to realize cascaded NOR gate and NAND gate \cite{wei2011cascaded}, a universal method to implement arbitrary cascaded logic gates is still a formidable technical challenge. 

Phase change materials featuring diverse structural and electronic transitions have emerged as concise yet efficient building blocks for realizing dynamically tunable optical devices \cite{lencer2008map}. Notably, vanadium dioxide (VO$_2$) undergoes an insulator-metal transition triggered by various external stimuli, including thermal, optical, electrical, electrochemical, mechanical, and magnetic approaches, which corresponds to a structural transformation from the monoclinic phase to the rutile phase \cite{shi2019recent,liu2018recent}. This intriguing transition induces a pronounced contrast in both electrical and optical properties, thereby enabling a myriad of tunable applications such as smart windows \cite{jaewoo2013suppression,gao2012nanoceramic}, memory metamaterials \cite{driscoll2009memory}, engineered dissipation in non-hermitian system \cite{harrington2022engineered}, optical switch \cite{markov2015optically}, switchable holography and digital encryption \cite{liu2025phase}. Moreover, VO$_2$ exhibits volatile nature and can even recover its insulator phase within nanoseconds, making it highly suitable for fast optical signal processing. 

Here, we leverage the distinctive properties of phase change material to design a Si-VO$_2$ hybrid directional coupler for all-optical switching and logic operations. Since VO$_2$ undergoes an insulator-metal transition around a temperature of 68$^\degree$C, incident pump light can be used as an external stimulus to modify its refractive index and extinction coefficient, thereby controlling evanescent wave coupling in the Si-VO$_2$ hybrid directional coupler \cite{park2026nonlinear,seoane2024ultra}. The propagation of probe light therefore depends on the phase state of VO$_2$. Building on this switching unit, we combine phase-controlled interference with the Si-VO$_2$ coupler to realize NOR, NAND, and XNOR responses in the same waveguide structure. We then investigate an auxiliary-light-driven inverting circuit to address output-level restoration. At the Boolean-function level, combining these logic responses with inversion gives OR, AND, and XOR, respectively. The following sections present the device geometry and coupling analysis, the steady-state optical--thermal response, and the logic and signal-restoration results. Together, these numerical results identify device-level building blocks relevant to future all-optical programmable gate arrays.

\begin{figure*}[t]
\centering
\includegraphics[width=\linewidth]{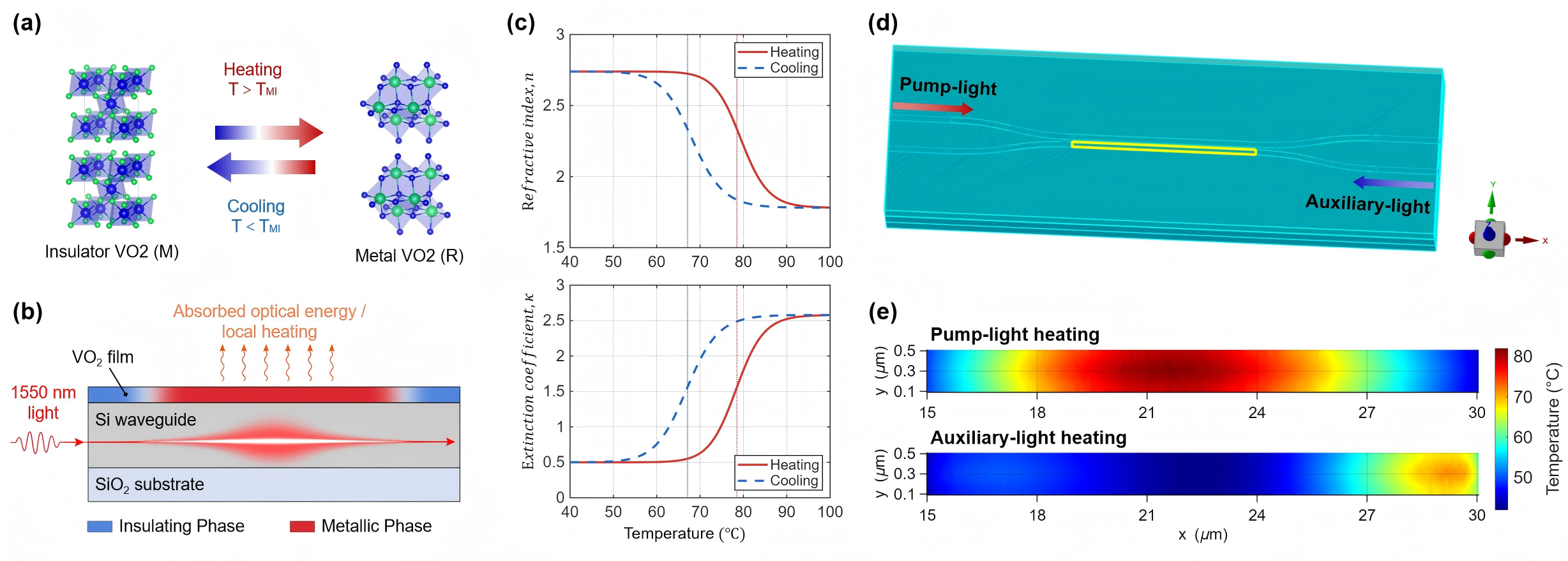}

\caption{Thermal distribution of all-optical switch based on Si-VO$_2$ hybrid directional coupler. (a) The VO$_2$ behaves as monoclinic phase at low temperature, where as it becomes rutile phase at high temperature. (b) By depositing the VO$_2$ thin film on top of silicon waveguide, the light at center wavelength of 1550nm can trigger its phase change. (c) The refractive index and extinction coefficient of VO$_2$ thin film with respect to temperature. (d) Schematic of Si-VO$_2$ hybrid directional coupler that are triggered by pump and auxiliary light, and (e) their corresponding thermal distribution.}
\label{figure_2}
\end{figure*}

\section{Architecture and Switching Principle}

Let us consider the architecture of universal OPGA as shown in Fig. \ref{figure_1}(a-b), including configurable logic block, I/O port, switch matrix, and routing resources. While this architecture of OPGA is analogous to the electronic FPGA, it has the potential to achieve great advantages of photonic signal processing with extensive reconfigurability for universal all-optical computing. To this end, we need to replace all building blocks with all-optical processing modules. The array and CLB in Fig. \ref{figure_1}(a-b) provide the architectural context; the present study focuses on the logic-gate function within the configurable block. Thus, we design a Si-VO$_2$ hybrid directional coupler to implement an all-optical switch as shown in Fig. \ref{figure_1}(c)(see Supplementary Note 1). In the logic circuit, the phase-control network selects the logic function, while the Si-VO$_2$ switching unit modulates the optical output according to its phase state. We therefore first establish the material parameters, coupling characteristics, and optical--thermal response of this switching unit.

\section{Device Design and Optical--Thermal Analysis}
\subsection{Material Parameters and Geometry}

The Si-VO$_2$ hybrid directional coupler was investigated using three-dimensional finite-difference time-domain (FDTD) simulations for its optical response and steady-state thermal simulations under continuous-wave optical excitation. As demonstrated in Fig. \ref{figure_2}(a-c), when the temperature is below 68$^\degree$C, the refractive index and extinction coefficients of VO$_2$ are set as $n_i=2.74$, $\kappa_i=0.5$ at center wavelength of 1550nm. Yet, when the temperature is higher than 68$^\degree$C, the refractive index and extinction coefficients of VO$_2$ become $n_m=1.78$, $\kappa_m=2.58$ \cite{parra2020integrated}. The insulating and metal state of VO$_2$ shows drastic difference in physical properties, which enables the practical implementation of all-optical switch. The Si-VO$_2$ hybrid directional coupler is designed on silicon-on-insulator (SOI) platform with a 220nm core silicon layer ($H_{si}$) and 2$\mu m$ buried oxide layer. The width of hybrid silicon waveguide is set to be $W_h$=420nm in the case of that of the regular silicon waveguide $W_h$=450nm. To satisfy the phase-match condition, the effective refractive index ($n_{eff}$) of hybrid waveguide should be equal to that of the regular silicon waveguide, where the $n_{eff}$ of regular silicon waveguide can be computed is 2.335947 by using the MODE solution solver in Lumerical. For sake of simplicity, the VO$_2$ thin film is deposited on the hybrid silicon waveguide such that its width equals to 420nm, and thus the optimal thickness of VO$_2$ calculated as 35.867nm(see Supplementary Note 2). The gap between two waveguides is fixed as 200nm.

\begin{figure*}[t]
\centering
\includegraphics[width=\linewidth]{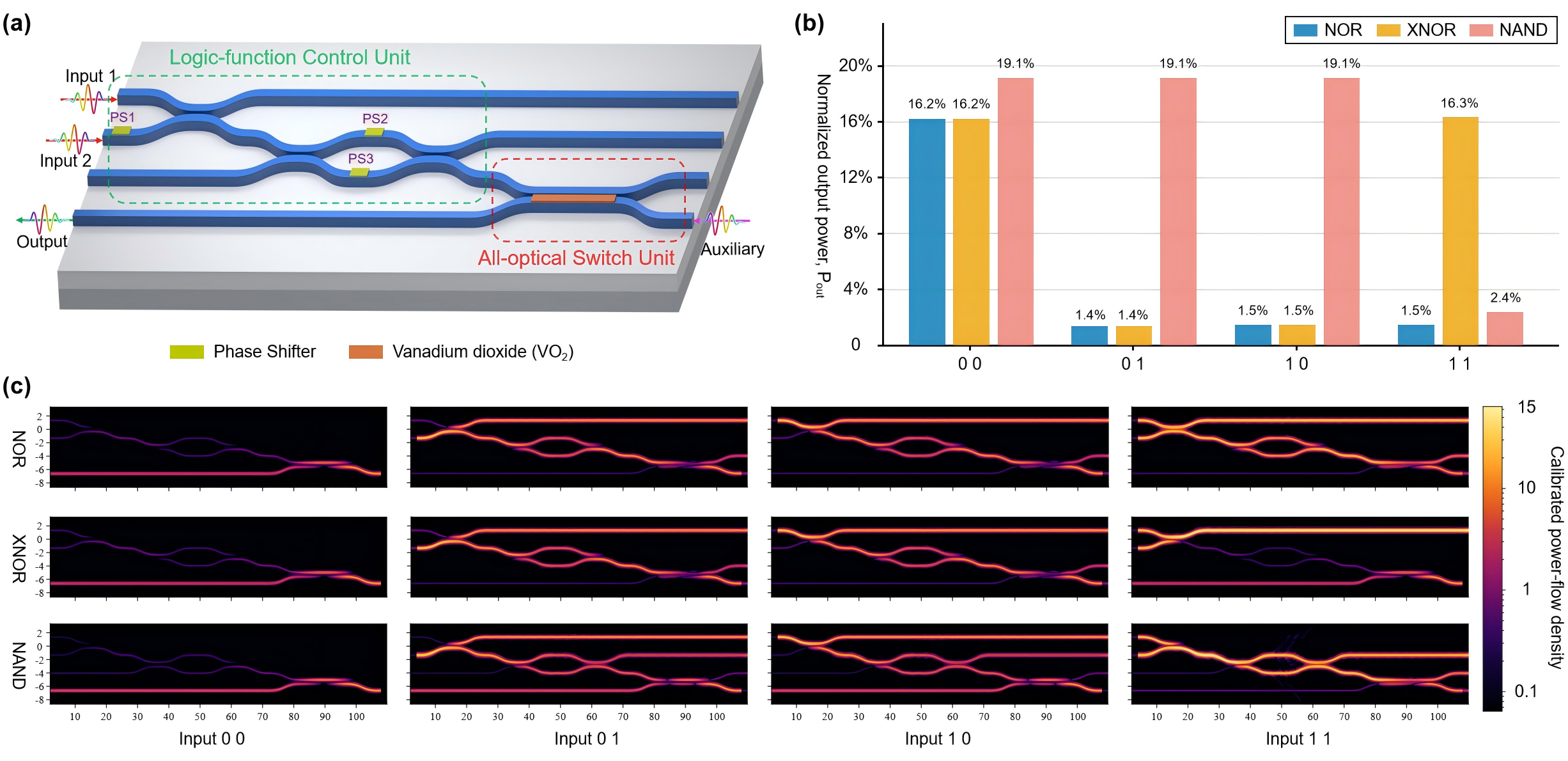}

\caption{Schematic of all-optical logic computation. (a) The device enables three-in-one all-optical logic gates by combining a phase-control network with a Si-VO$_2$ hybrid directional coupler on a silicon chip. The phase shifters provide the phase settings used to select the logic function. (b) The simulation results of all-optical NOR, XNOR, NAND logic gates. (c) The simulation of optical field distribution in the waveguides.}
\label{figure_3}
\end{figure*}

\subsection{Coupled-Mode Analysis}

When optical power is launched into waveguide A, the optical power in the two waveguides of the hybrid directional coupler can be expressed using coupled-mode theory as
\begin{equation}
\begin{split}
|A(L)|^2&=cos^2(L\sqrt{\kappa^2+\delta^2})\\
&\quad+(\frac{\delta^2}{\delta^2+\kappa^2})sin^2(L\sqrt{\kappa^2+\delta^2}),\\
|B(L)|^2&=(\frac{\kappa^2}{\delta^2+\kappa^2})sin^2(L\sqrt{\kappa^2+\delta^2}),
\end{split}
\end{equation}
where $\kappa$ is coupling coefficient and $\delta=\Delta\beta/2=(\beta_A-\beta_B)/2$ is propagation constant mismatch in which $\beta_A$ and $\beta_B$ are propagation constants of waveguides A and B, respectively \cite{marom1984relation,tian2026non}. When taking the loss into consideration, the output of two waveguides should be multiplied by a factor of $exp(-\alpha z)$, where $\alpha$ is absorption coefficient that is generally different for on- and off- state. In the ideal lossless, phase-matched case, complete power transfer between waveguides A and B requires $\beta_A=\beta_B$.

Following the effective-index matching described above, the coupled-supermode analysis gives a nominal coupling length of $L_c^{(0)}=11.561~\mu\mathrm{m}$ at 1550 nm\cite{huang1994coupled}. This provides an initial estimate rather than the final device length. Full-wave three-dimensional FDTD simulations were therefore used to account for the asymmetric waveguide geometry, VO$_2$-induced loss, and state-dependent modal evolution.

Under Signal-port excitation, a refined scan over 14.5--15.5 $\mu$m selects a VO$_2$-covered interaction length of $15.07~\mu\mathrm{m}$. At this length, the insulating- and metallic-state Output-port transmissions are $T_{\mathrm{out}}^{\mathrm I}=0.2952$ and $T_{\mathrm{out}}^{\mathrm M}=0.0078$, giving $ER=10\log_{10}(T_{\mathrm{out}}^{\mathrm I}/T_{\mathrm{out}}^{\mathrm M})\approx15.79$ dB. The $15.07~\mu\mathrm{m}$ interaction length was used in the subsequent switching and logic-gate simulations. The supermode profiles, direction-dependent power transfer, and detailed scan are provided in Supplementary Note 3 and Figs. S4--S6.

\subsection{Optical--Thermal Response}

Having established the optical response for the two VO$_2$ phase states, we next examine the optical heating conditions relevant to driving the phase transition. The thermal distributions are shown in Fig. \ref{figure_2}(d-e). Here we note that our simulation uses a continuous wave laser. For control light with power of 5mW, the local temperature of VO$_2$ thin film can reach 68$^\degree$C, providing the thermal condition for the insulator-metal transition. In contrast, signal light with the same power produces more localized heating, while a substantial portion of the VO$_2$ region remains below the transition temperature. This direction-dependent heating supports the use of Control-port excitation to tune the Si-VO$_2$ switching unit \cite{cheng2018device,shen2026phase,parra2021low}. Further details of the optical--thermal simulations are provided in Supplementary Note~4.

\section{Reconfigurable All-Optical Logic Gates}

Building on the switching unit described above, we combine the Si-VO$_2$ hybrid directional coupler with a phase-controlled interferometric network to implement reconfigurable all-optical logic. Different phase settings select NOR, NAND, and XNOR responses within the same waveguide layout, as shown in Fig. \ref{figure_3}(a). Binary inputs 0 and 1 correspond to the absence and presence of an input optical signal, respectively. Two input signals Input1 and Input2 with different combinations of digits 0 and 1 are coupled into the top-left waveguides, where a directional coupler is used to perform logic computation. When the phase shifter of PS1 is $0$, the constructive interference leads a transformation from input signals to output behaves as 00$\rightarrow$0, 01$\rightarrow$0.5, 10$\rightarrow$0.5 and 11$\rightarrow$2, where 0.5 and 2 indicate that the optical power is halved and doubled, respectively. When the phase shifter of PS1 is $\pi$, destructive interference suppresses the output for input 11, while input 00 also yields zero output. The single-input cases 01 and 10 each yield a relative output power of 0.5, but their output fields have opposite phases. Additional amplitude modulation is implemented by using Mach-Zehnder interferometer, thus the optical power would be halved when $PS2=PS3$, and keeps unchanged when $PS2-PS3=\pi$. The Si-VO$_2$ unit shown in Fig. \ref{figure_1}(c) then provides the state-dependent optical switching response.
\begin{table}[!ht]
\centering
\fontsize{8.5}{10.5}\selectfont
\setlength{\tabcolsep}{3pt}
\renewcommand{\arraystretch}{1.16}
\begin{tabular*}{\columnwidth}{@{\extracolsep{\fill}}lccccc@{}}
\toprule
Gate & Input 1 & Input 2 & $\mathrm{PS}_1$ & $\mathrm{PS}_2-\mathrm{PS}_3$ & Output (\%)\\
\midrule
\multirow{4}{*}{NOR} & 0 & 0 & \multirow{4}{*}{$0$} & \multirow{4}{*}{$0$} & 16.2\\
 & 0 & 1 & & & 1.4\\
 & 1 & 0 & & & 1.5\\
 & 1 & 1 & & & 1.5\\
\midrule[0.3pt]
\multirow{4}{*}{NAND} & 0 & 0 & \multirow{4}{*}{$0$} & \multirow{4}{*}{$\pi$} & 19.1\\
 & 0 & 1 & & & 19.1\\
 & 1 & 0 & & & 19.1\\
 & 1 & 1 & & & 2.4\\
\midrule[0.3pt]
\multirow{4}{*}{XNOR} & 0 & 0 & \multirow{4}{*}{$\pi$} & \multirow{4}{*}{$0$} & 16.2\\
 & 0 & 1 & & & 1.4\\
 & 1 & 0 & & & 1.5\\
 & 1 & 1 & & & 16.3\\
\bottomrule
\end{tabular*}
\caption{Phase settings and normalized output powers for the reconfigurable all-optical logic gates. The reference power is 5mW.}
\end{table}
Specifically, when $PS1=0$ and $PS2=PS3$, this waveguide structure realizes an all-optical NOR gate. When $PS1=0$ and $PS2-PS3=\pi$, it realizes an all-optical NAND gate. When $PS1=\pi$ and $PS2=PS3$, it realizes an all-optical XNOR gate. The phase settings were selected by scanning the phase shifts; here, the phase shifters are described by their phase-control function. Non-volatile phase shifters offer a possible route to retaining such settings \cite{matthew2021nonvolatile}.

The normalized output powers and optical-field distributions obtained by FDTD are shown in Fig. \ref{figure_3}(b-c). Table I summarizes all twelve input--function combinations. The output powers are normalized to a reference power of 5mW, which is also the specified auxiliary-light power. These results establish the distinct logic responses of the phase-programmed circuit. An auxiliary-light-assisted NOT function based on interference is described separately in Supplementary Note 5; the next section examines an inverting circuit aimed at restoring the output level.

\section{All-Optical Amplification}

\begin{figure}[tb]
\centering
\includegraphics[width=\linewidth]{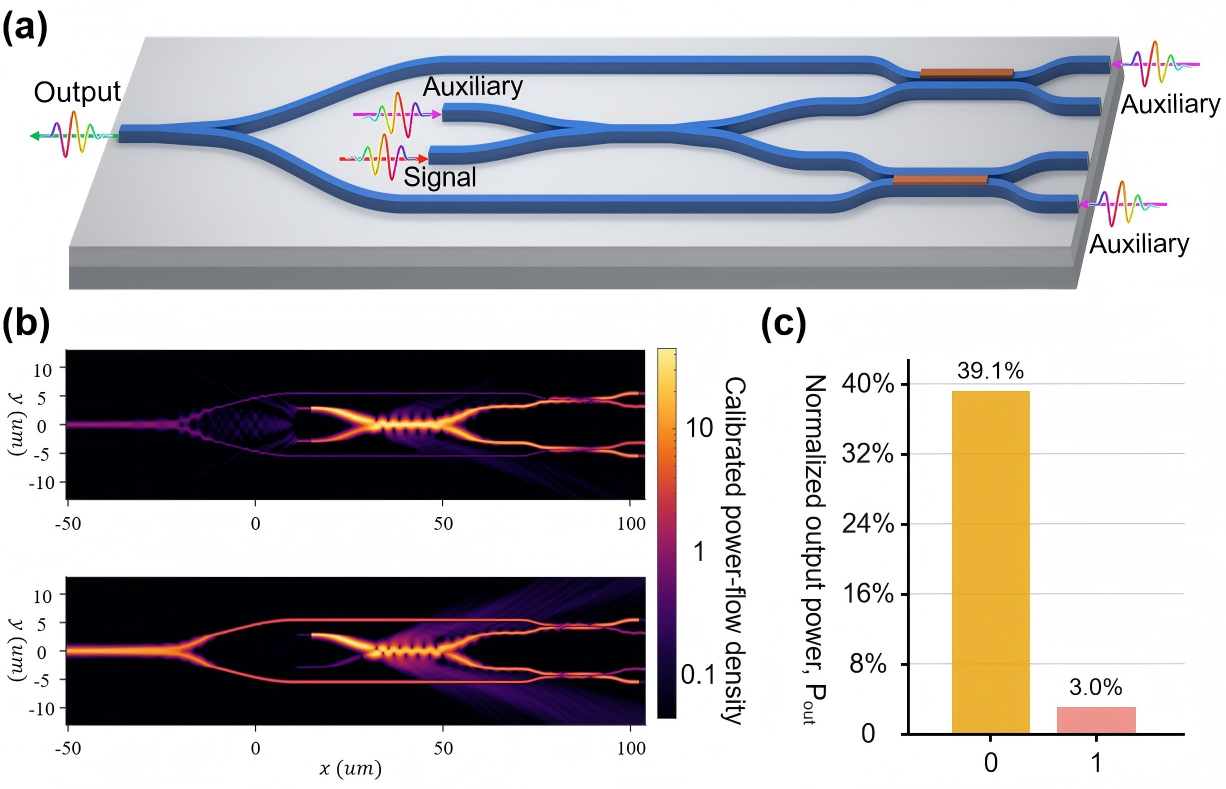}

\caption{Auxiliary-light-assisted inverting signal-restoration circuit. (a) Circuit layout with two Si-VO$_2$ hybrid directional couplers and an output combiner. (b) Simulated optical-field distributions. (c) Normalized output powers for input states 0 and 1, corresponding to input powers of 0 and 20\% of the 5mW reference power. The outputs are 39.1\% and 3.0\%, respectively, showing an inverting response.}
\label{figure_4}
\end{figure}

Although the reconfigurable circuit produces distinct high and low output levels, its high-state output remains below 20\% of the 5mW reference power. This motivates the investigation of an auxiliary-light-driven circuit for output-level restoration. The circuit in Fig. \ref{figure_4}(a) combines two Si-VO$_2$ hybrid directional couplers and an output combiner, and its simulated input--output mapping exhibits an inverting response.

Simply combining a logic output with auxiliary light can also raise the low output level. To address this issue, two parallel Si-VO$_2$ hybrid directional couplers are used to improve the contrast between the output states, followed by a regular directional coupler that combines their outputs. The FDTD results in Fig. \ref{figure_4}(b-c) show that input powers of 0 and 20\% map to output powers of 39.1\% and 3.0\%, respectively, with all values normalized to the same 5mW reference power. The auxiliary-light power is also set to 5mW. This mapping combines logic inversion with an increased high output level, giving an output contrast of approximately 11.14dB. The increased output level is supported by the auxiliary optical inputs.

At the Boolean-function level, applying inversion to NOR, NAND, and XNOR gives OR, AND, and XOR, respectively. The calculated response therefore motivates the use of the circuit as an inverting restoration stage for future cascaded operation. The present results characterize the individual circuit; direct interconnection with the preceding logic gate and a subsequent stage remains to be verified. Together, the reconfigurable logic circuit and the inverting restoration circuit provide building blocks for further investigation of all-optical programmable gate arrays.

\FloatBarrier
\section{Conclusions}

Phase change material vanadium dioxide offers an alternative paradigm for implementing an all-optical switch through an integrated Si-VO$_2$ hybrid directional coupler, potentially inspiring more practical methods for all-optical programmable gate arrays. In this work, numerical optical and steady-state thermal analyses were used to examine the switching unit, followed by reconfigurable logic and inverting signal-restoration circuits. The selected interaction length of 15.07$\mu$m gives an Output-port extinction ratio of approximately 15.79dB between the insulating and metallic states, while 5mW Control-port excitation provides heating conditions relevant to the phase transition. Phase control enables NOR, NAND, and XNOR responses in one waveguide layout. The separate auxiliary-light-driven circuit maps normalized inputs of 0/20\% to outputs of 39.1\%/3.0\%, combining inversion with output-level restoration.

These results support further investigation of phase-change-based logic building blocks. Future work should establish directly interconnected multistage operation, transient switching and recovery, and robustness to fabrication and phase-setting variations. Possible routes to modifying the pumping requirements include W-doped VO$_2$ to lower the transition temperature \cite{wang2016single,chen2022room} and photonic structures that enhance light--matter interaction \cite{liu2026femto}. Their impact on switching energy and system performance requires further evaluation. These steps would connect the present device-level results to larger-scale programmable photonic circuits.

\FloatBarrier
\bmsubsection*{Supporting Information}
Supporting Information is available from the Wiley Online
Library or from the author.

\bmsubsection*{Acknowledgments}
This work is supported by the National Natural Science Foundation of China (12574400), the Major Scientific Instrument Program of the National Natural Science Foundation of China (62427818), the Joint Funds of the National Natural Science Foundation of China (U25A20502).

\bmsubsection*{Conflicts of Interest}
The authors declare no conflicts of interest.

\bmsubsection*{Data Availability Statement}
The data that support the findings of this study are available
from the corresponding author upon reasonable request.

\FloatBarrier
\clearpage
\bibliography{apssamp}
\end{document}


\begin{titlepage}
\centering
\vspace*{8mm}
{\LARGE\bfseries Supplementary materials for \\Universal all-optical programmable gate array through integrated phase change material\par}
\vspace{10mm}
{\large Xishang Shi\textsuperscript{1}, Feng Wang\textsuperscript{1}, Yunhao Yao\textsuperscript{1}, Shenghang Zhou\textsuperscript{1}, Yulin Deng\textsuperscript{1}, Xing Yu\textsuperscript{1}, Yalin Zhang\textsuperscript{1}, Furao Wang\textsuperscript{1}, Yuanyuan Chen\textsuperscript{1}, Qian Chen\textsuperscript{1,2}, Xiubao Sui\textsuperscript{1}\par}
\vspace{7mm}
\textsuperscript{1}School of Electronic and Optical Engineering, Nanjing University of Science and Technology, Nanjing 210094, China\par
\vspace{4mm}
\textsuperscript{2}School of Information and Communication Engineering, North University of China, Taiyuan 030051, China\par
\vspace{4mm}
\vspace{4mm}
Yuanyuan Chen: \href{mailto:yuanyuanchen@njust.edu.cn}{yuanyuanchen@njust.edu.cn}\par
Xiubao Sui: \href{mailto:suixb@njust.edu.cn}{suixb@njust.edu.cn}\par
\end{titlepage}
\setcounter{page}{2}

\noindent \textbf{Supplementary Note 1 \\Structure and switching characteristics of the Si-VO$_2$ hybrid directional coupler}
\setlength{\parskip}{0.35\baselineskip}

The fundamental switching unit is implemented using a Si-VO$_2$ hybrid directional coupler, as schematically illustrated in Fig. S1. The device consists of two parallel silicon waveguides separated by a subwavelength coupling gap, with a thin VO$_2$ layer deposited on the coupling section of one waveguide. Light is launched from the Signal port on the right-hand side of the device, while the transmitted optical power is collected from the Control and Output ports on the left-hand side\cite{miller2018optical,markov2015optically,shibuya2019silicon,jung2022integrated}. The final geometrical parameters, including the silicon waveguide widths, waveguide height, coupling gap, VO$_2$ thickness, and interaction length, are summarized in Table S1. The optimization of the VO\(_2\) thickness and interaction length is discussed separately in Supplementary Notes 2 and 3, respectively.

\begin{figure}[H]
\centering
\includegraphics[width=0.8\linewidth]{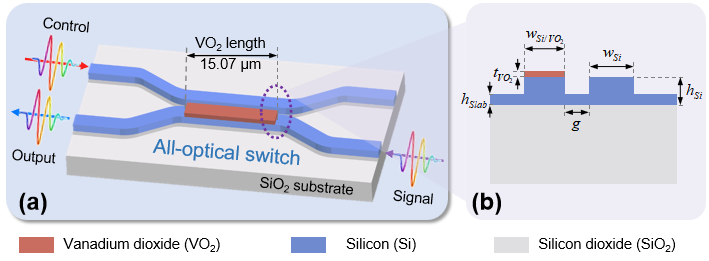}

\caption{Structure of the Si--VO$_2$ hybrid directional coupler. (a) Three-dimensional schematic and port configuration. (b) Cross-sectional geometry of the coupling region.}
\label{Fig.S1}
\end{figure}

\begin{table}[H]
    \centering
    \begin{tabular}{c@{\hspace{1.0cm}}c@{\hspace{0.5cm}}c}
        \hline
        Parameter & Symbol & Value \\
        \hline
        Silicon waveguide height & $h_{\mathrm{Si}}$ & 220 nm \\
        Hybrid waveguide width & $w_{\mathrm{Si/VO_2}}$ & 420 nm \\
        Reference waveguide width & $w_{\mathrm{Si}}$ & 450 nm \\
        Coupling gap & $g$ & 200 nm \\
        VO$_2$ thickness & $t_{\mathrm{VO_2}}$ & 35.867 nm \\
        Interaction length & $L_{\mathrm{int}}$ & 15.07 um \\
        VO$_2$ length & $L_{\mathrm{VO_2}}$ & 15.07 um \\
        Slab thickness & $h_{\mathrm{Slab}}$ & 90 nm \\
        \hline
    \end{tabular}
    \caption{ Structural parameters of the Si--VO$_2$ hybrid directional coupler.}
    \label{tab:example}
\end{table}

The optical response of the device is governed by the substantial contrast in the complex refractive index of VO$_2$ between its insulating and metallic phases\cite{shao2018recent,verleur1968optical,wang2025phase}. In the insulating state, the optical properties of VO$_2$ determine the modal characteristics of the hybrid waveguide. In the metallic state, the changes in both the real and imaginary parts of the refractive index modify the propagation constant and optical attenuation of the hybrid waveguide. Consequently, the optical power transfer between the two coupled waveguides is redistributed, giving rise to distinct output-routing states.

The optical field distributions were calculated using three-dimensional finite-difference time-domain (FDTD) simulations, with the fundamental TE$_0$ mode at 1550 nm launched from the signal port. As shown in Fig. S2(a), when VO$_2$ is in the insulating state, the optical signal launched from the Signal port is predominantly routed to the Output port, with transmissions of 29.7\% and 3.1\% at the Output and Control ports, respectively. In contrast, when VO$_2$ is in the metallic state, the dominant output is redirected to the Control port, yielding transmissions of 13.2\% and 0.8\% at the Control and Output ports, respectively (Fig. S2(b),(c)). These distinct routing states constitute the fundamental switching mechanism employed in the subsequent all-optical logic operations\cite{markov2015optically,shibuya2019silicon,wong2019broadband}.

\begin{figure}[H]
\centering
\includegraphics[width=0.76\linewidth]{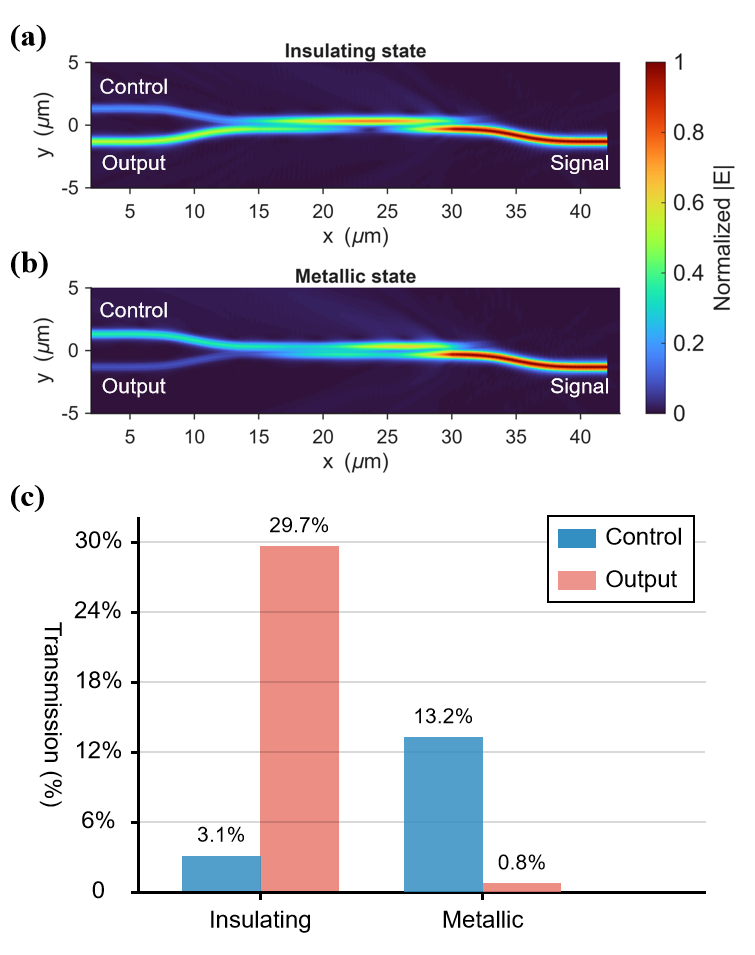}

\caption{Optical switching characteristics of the Si--VO$_2$ hybrid directional coupler at 1550 nm. (a,b) Normalized optical-field distributions with VO$_2$ in the insulating and metallic states, respectively, for excitation from the Signal port. (c) Corresponding transmissions at the Control and Output ports for the two VO$_2$ states.}
\label{Fig.S2}
\end{figure}

Therefore, the Si--VO$_2$ hybrid directional coupler provides two distinct optical routing states controlled by the phase state of VO$_2$, serving as the fundamental switching unit for the all-optical logic architecture presented in the main text. The effective-index matching and optimization of the VO$_2$ thickness are discussed in Supplementary Note 2, while the determination of the optimized interaction length and the corresponding power-transfer characteristics is presented in Supplementary Note 3.

\clearpage
\noindent \textbf{Supplementary Note 2 \\Effective-index matching and optimization of VO$_2$ thickness}
\setlength{\parskip}{0.35\baselineskip}

The thickness of the VO$_2$ layer plays a critical role in determining the propagation characteristics of the Si--VO$_2$ hybrid waveguide and, consequently, the coupling behavior of the directional coupler. To determine an appropriate VO$_2$ thickness, eigenmode calculations were performed using the built-in eigenmode solver of the mode source in Ansys Lumerical FDTD. The design procedure was based on matching the real part of the effective refractive index of the Si--VO\(_2\) hybrid waveguide to that of the reference silicon waveguide at the operating wavelength of 1550 nm\cite{xu2019low,zhang2024tunable}. 

A reference silicon waveguide with a width of 450 nm and a height of 220 nm was first constructed, as shown in Fig. S3(a). The fundamental transverse-electric (TE\(_0\)) mode was calculated at a wavelength of 1550 nm using the eigenmode solver embedded in the FDTD mode source. The corresponding effective refractive index was found to be
\begin{equation}
n_{\mathrm{eff,Si}} = 2.335947.
\end{equation}
This value was subsequently used as the target effective index for determining the geometry of the Si--VO$_2$ hybrid waveguide.

A separate Si--VO\(_2\) hybrid waveguide with a silicon waveguide width of 420 nm and a height of 220 nm was then constructed by introducing a VO\(_2\) thin film on top of the silicon waveguide. The silicon waveguide geometry was kept fixed, while the VO\(_2\) thickness \(t_{\mathrm{VO_2}}\) was systematically varied. Since the phase-matching condition is primarily governed by the propagation constant, the real part of the effective refractive index of the fundamental TE mode was calculated as a function of VO$_2$ thickness.

\begin{figure}[H]
\centering
\includegraphics[width=\linewidth]{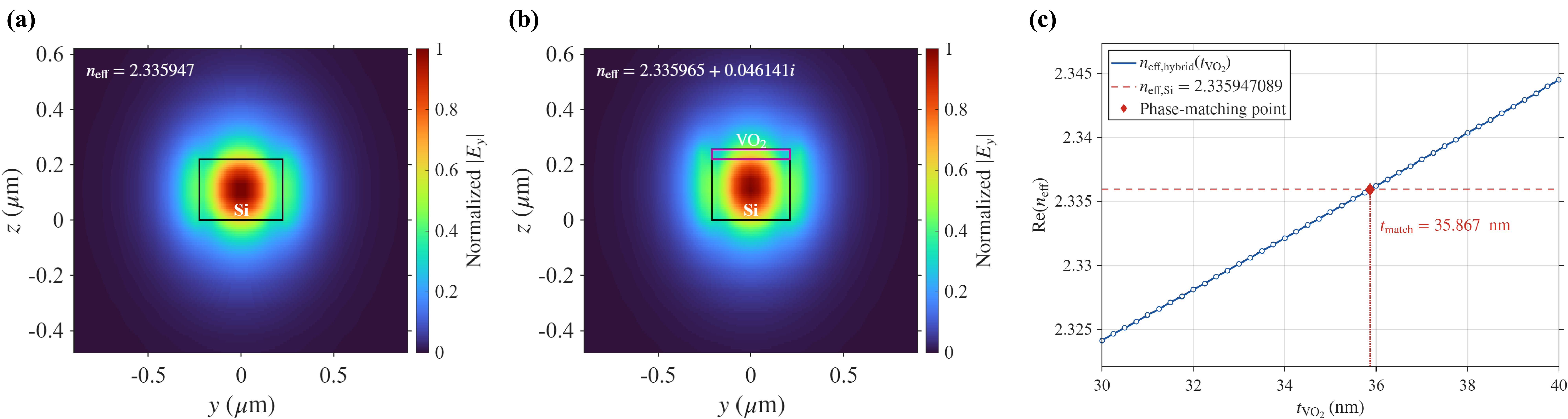}

\caption{Effective-index matching and optimization of the VO\(_2\) thickness.
(a) Normalized \(|E_y|\) distribution of the fundamental TE mode in the reference silicon waveguide at 1550 nm, with \(n_{\mathrm{eff}}=2.335947\). (b) Normalized \(|E_y|\) distribution of the fundamental TE mode in the Si--VO\(_2\) hybrid waveguide, with \(n_{\mathrm{eff}}=2.335965+0.046141i\). (c) Real part of the effective refractive index of the hybrid waveguide as a function of VO\(_2\) thickness. The phase-matching point occurs at \(t_{\mathrm{VO_2}}=35.867\) nm.}
\label{Fig.S3}
\end{figure}

For the coupled-waveguide configuration, the phase-matching condition can be expressed as
\begin{equation}
Re(\beta_{\mathrm{Si}}) \approx Re(\beta_{\mathrm{Hybrid}}),
\end{equation}
where \(\beta_{\mathrm{Si}}\) and \(\beta_{\mathrm{Hybrid}}\) denote the propagation constants of the reference silicon waveguide and the Si--VO\(_2\) hybrid waveguide, respectively. Since
\begin{equation}
Re(\beta)=\frac{2\pi}{\lambda}
\operatorname{Re}(n_{\mathrm{eff}}),
\end{equation}
the phase-matching condition can equivalently be written as
\begin{equation}
\operatorname{Re}\left(n_{\mathrm{eff,Si}}\right)
\approx
\operatorname{Re}\left(n_{\mathrm{eff,hybrid}}\right).
\end{equation}

The calculated effective refractive index of the Si--VO$_2$ hybrid waveguide as a function of VO$_2$ thickness is presented in Fig. S3(c). The effective index varies continuously with increasing VO$_2$ thickness owing to the progressively enhanced interaction between the guided optical mode and the VO$_2$ layer. A horizontal reference corresponding to \(n_{\mathrm{eff,Si}}=2.335947\) was used to identify the phase-matching condition.

At a VO$_2$ thickness of approximately 35.867 nm, the effective refractive index of the hybrid waveguide reaches
\begin{equation}
    Re(n_{\mathrm{eff,hybrid}})=2.335965,
\end{equation}
which closely matches the effective refractive index of the reference silicon waveguide. The difference between the two effective indices is therefore only
\begin{equation}
    \Delta n_{\mathrm{eff}}=\left|Re(n_{\mathrm{eff,hybrid}})-n_{\mathrm{eff,Si}}\right|=1.8\times10^{-5}.
\end{equation}
Accordingly, a VO$_2$ thickness of 35.867 nm was selected for the subsequent directional-coupler design\cite{shao2018recent,verleur1968optical}.

The near matching of the real parts of the propagation constants minimizes the phase mismatch between the two waveguides in the insulating state and facilitates optical power transfer within the coupling region. The selected VO\(_2\) thickness therefore establishes the phase-matching condition used for the subsequent device optimization. Effective-index matching alone, however, does not determine the optimal interaction length. The final interaction length was determined from full-wave simulations of the power-transfer characteristics and is discussed separately in Supplementary Note 3.

\clearpage
\noindent \textbf{Supplementary Note 3 \\Determination of the optimized interaction length}
\setlength{\parskip}{0.35\baselineskip}

After determining the VO\(_2\) thickness required for near phase matching, the interaction length of the Si--VO\(_2\) hybrid directional coupler was initially estimated using conventional coupled-mode theory\cite{huang1994coupled}. For a directional coupler, the optical power exchange between the two waveguides can be described by the supermodes supported by the coupled-waveguide system. The propagation constants of the two supermodes are expressed as
\begin{equation}
\beta_{+}=\frac{2\pi}{\lambda}n_{\mathrm{eff},+},
\qquad
\beta_{-}=\frac{2\pi}{\lambda}n_{\mathrm{eff},-},
\end{equation}
where \(n_{\mathrm{eff},+}\) and \(n_{\mathrm{eff},-}\) are the effective refractive indices of the two coupled supermodes. Under the conventional coupled-mode approximation, the nominal coupling length can be estimated from the difference between the real parts of the two supermode propagation constants as
\begin{equation}
L_{c}^{(0)} = \frac{\pi}
{\left|\mathrm{Re}(\beta_{+})-\mathrm{Re}(\beta_{-})\right|} = \frac{\lambda}
{2\left|\mathrm{Re}(n_{\mathrm{eff},+})-\mathrm{Re}(n_{\mathrm{eff},-})\right|}.
\end{equation}

\begin{figure}[H]
\centering
\includegraphics[width=\linewidth]{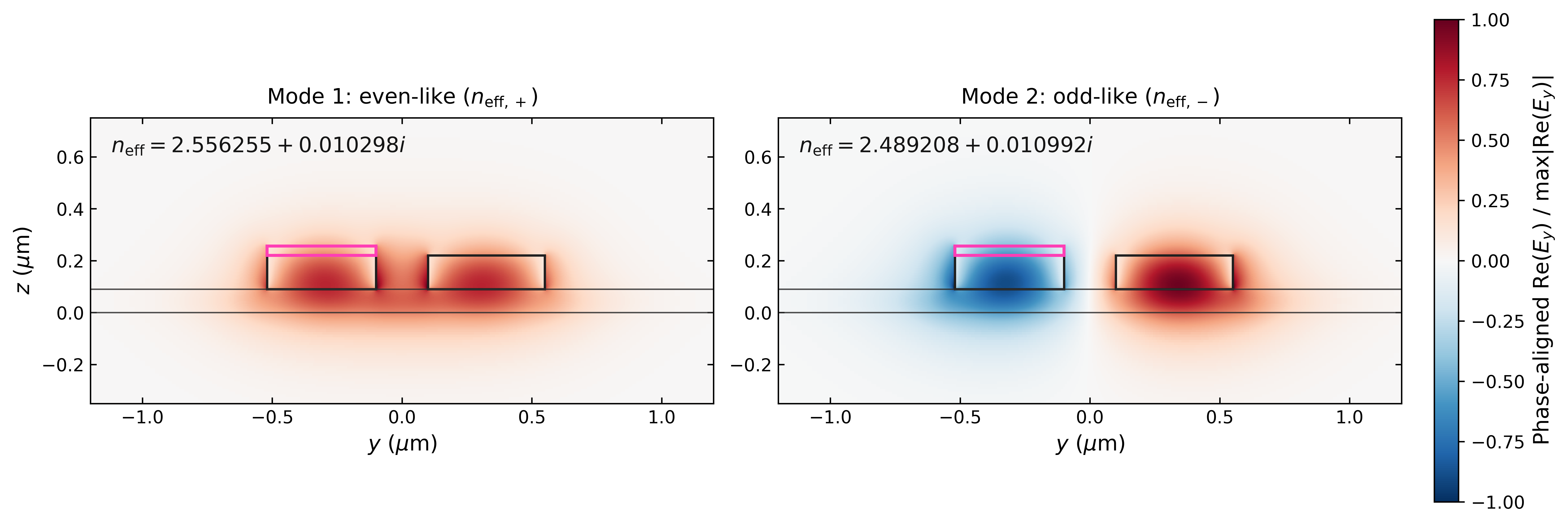}

\caption{Supermodes of the Si--VO\(_2\) hybrid directional coupler at 1550 nm. Normalized \(E_y\) distributions of the two coupled supermodes, showing the even-like and odd-like field profiles used to estimate the nominal coupling length\cite{huang1994coupled,xu2019low,zhang2024tunable}.}
\label{Fig.S4}
\end{figure}

Using the calculated supermode indices at 1550 nm, the corresponding theoretical coupling length was estimated to be approximately
\begin{equation}
L_{c}^{(0)}=11.561~\mu\mathrm{m}.
\end{equation}
The theoretical value of \(L_c^{(0)}\) provides an initial estimate of the characteristic power-transfer length. Full-wave FDTD simulations, however, show that the maximum power transfer for excitation from the Control port occurs at a shorter interaction length of approximately
\begin{equation}
L_{tr}=9.239~\mu\mathrm{m}.
\end{equation}
This discrepancy reflects the fact that the complete device differs from the idealized coupled-waveguide model assumed in the supermode analysis\cite{xu2019low,zhang2024tunable}. Importantly, this length characterizes the power-transfer behavior for Control-port excitation and does not directly correspond to the operating condition required for the final switching configuration, in which light is launched from the Signal port.

\begin{figure}[H]
\centering
\includegraphics[width=0.7\linewidth]{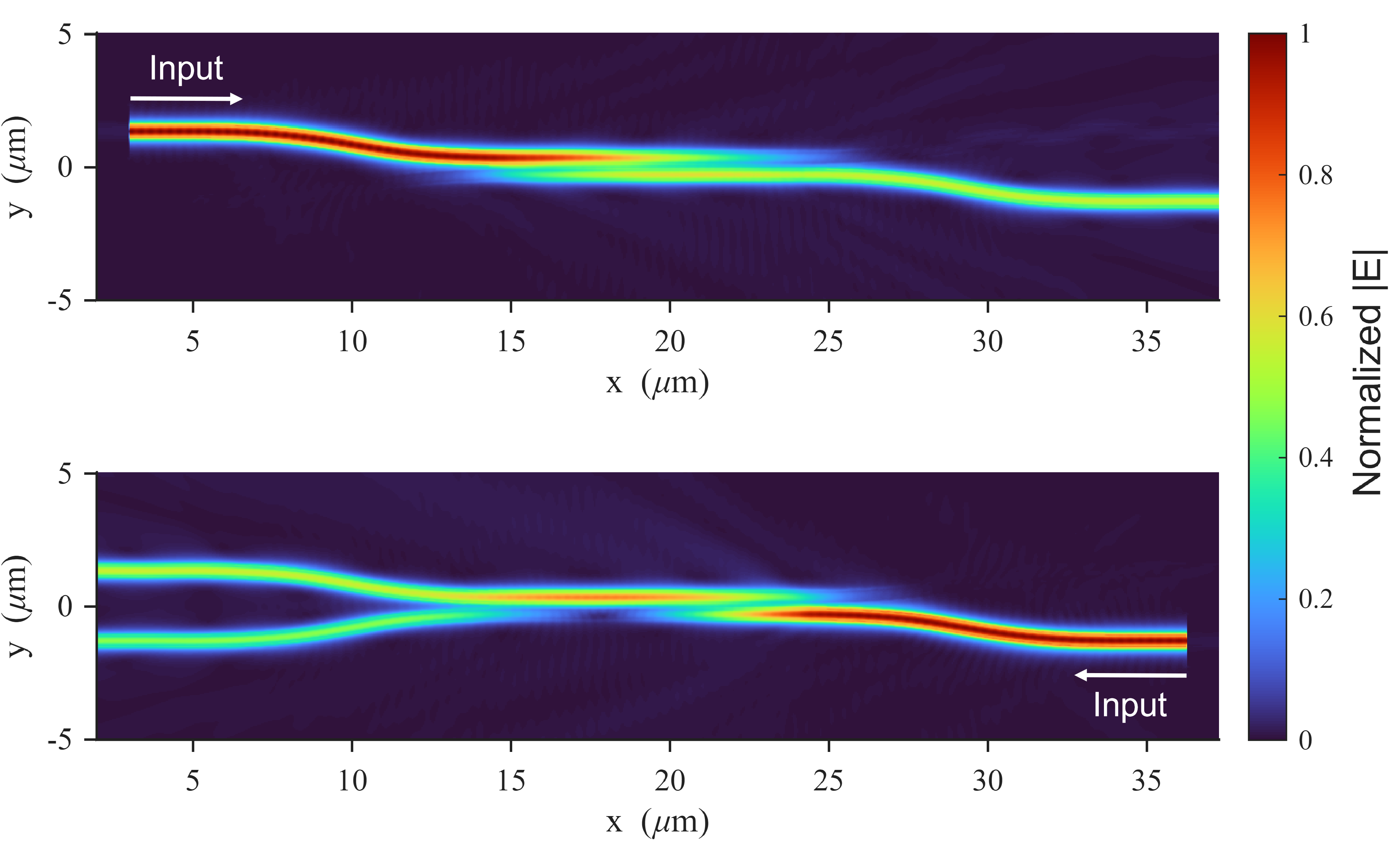}

\caption{Asymmetric power-transfer evolution under excitation from different ports with VO\(_2\) in the insulating state. Optical-field distributions for excitation from the Control port (upper) and Signal port (lower) using the same interaction length and VO\(_2\) state.}
\label{Fig.S5}
\end{figure}
Full-wave FDTD simulations further reveal an asymmetric power-transfer behavior when the device is excited from opposite sides. When light is launched from the Control port, substantial power transfer to the opposite waveguide occurs over an interaction length close to the characteristic coupling length predicted by the supermode analysis. In contrast, excitation from the Signal port does not produce an identical power-transfer evolution over the same interaction distance as shown in Fig. S5. This difference in the internal power-transfer evolution indicates that the interaction length required for the intended Signal-to-Output/Control routing operation cannot be determined directly from the conventional coupling-length expression alone.

Consequently, the final interaction length was determined from full-wave three-dimensional FDTD simulations of the complete device. A preliminary search first localized the appropriate interaction-length range to approximately \(15~\mu\mathrm{m}\). A refined parameter scan was then performed by varying the VO\(_2\)-covered interaction length from 14.5 to 15.5 \(\mu\mathrm{m}\), while all other geometrical parameters were kept unchanged. For each interaction length, the transmission at the Output port was extracted under Signal-port excitation for both the insulating and metallic states of VO\(_2\).
\begin{equation}
ER = 10\log_{10}\left(
\frac{T_{\mathrm{out}}^{\mathrm{I}}}
{T_{\mathrm{out}}^{\mathrm{M}}}
\right)
\end{equation}
where \(T_{\mathrm{out}}^{\mathrm I}\) and \(T_{\mathrm{out}}^{\mathrm M}\) denote the Output-port transmissions for the insulating and metallic states of VO\(_2\), respectively. The interaction length was selected to provide a large transmission contrast between the two phase states while maintaining a sufficiently high Output-port transmission in the insulating state.

As shown in Fig. S6, the extinction ratio reaches its maximum in the vicinity of an interaction length of \(15.07~\mu\mathrm{m}\). At the selected operating point, the calculated Output-port transmissions are \(T_{\mathrm{out}}^{\mathrm I}=0.2952\) and \(T_{\mathrm{out}}^{\mathrm M}=0.0078\), corresponding to an extinction ratio of approximately \(15.79~\mathrm{dB}\). This operating point therefore provides a pronounced transmission contrast between the insulating and metallic states while retaining a relatively high transmission in the insulating state.

\begin{figure}[H]
\centering
\includegraphics[width=\linewidth]{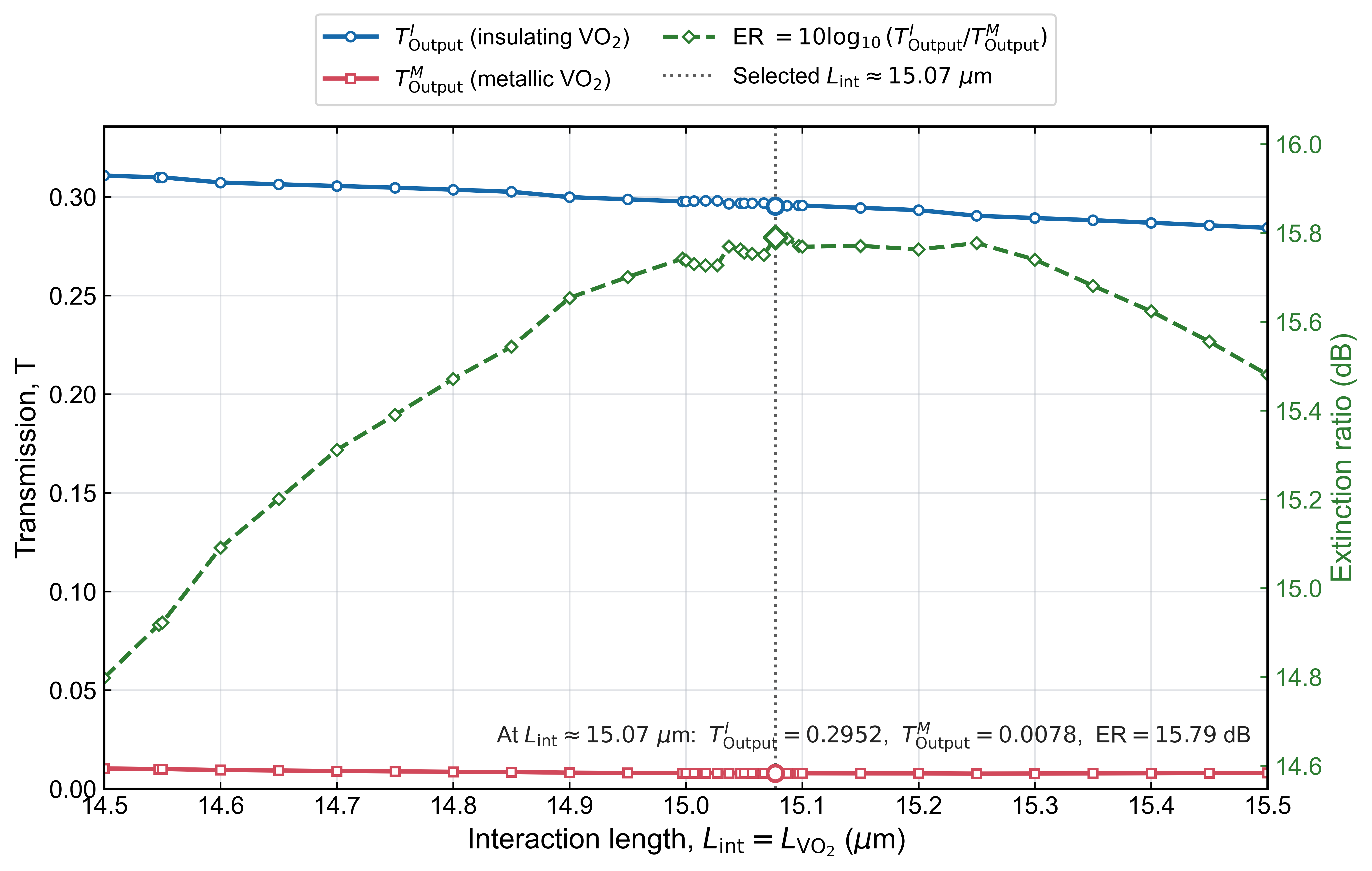}

\caption{Refined optimization of the interaction length of the Si--VO\(_2\) hybrid directional coupler.}
\label{Fig.S6}
\end{figure}

Accordingly, an interaction length of approximately \(15.07~\mu\mathrm{m}\) was selected for the final Si--VO\(_2\) hybrid directional coupler. The optimized interaction length is therefore determined from the full-device transmission characteristics rather than solely from the nominal coupling length predicted by the supermode model. This procedure accounts for the asymmetric waveguide geometry, VO\(_2\)-induced optical loss, and the state-dependent modal evolution of the hybrid directional coupler. The resulting interaction length is subsequently used throughout the all-optical switching and logic-gate simulations.

\clearpage
\noindent \textbf{Supplementary Note 4 \\ Optical--thermal response of the VO$_2$ layer}
\setlength{\parskip}{0.35\baselineskip}

To evaluate the optically induced thermal response of the VO\(_2\) layer, sequential optical--thermal simulations were performed using Ansys Lumerical FDTD and HEAT. The optical field distribution was first calculated using three-dimensional FDTD simulations. A three-dimensional absorbed-power monitor covering the VO\(_2\) layer was employed to obtain the spatial distribution of the absorbed optical power, \(P_{\mathrm{abs}}(x,y,z)\). The resulting absorbed-power distribution was then exported and imported into the HEAT solver as a volumetric heat source. The same device geometry was retained in the thermal model to calculate the resulting steady-state temperature distribution\cite{wong2019broadband,shibuya2020switching,jung2022integrated}.

Figure S7(a) illustrates the optical--thermal simulation configuration. In the following discussion, excitation from the Control port is referred to as the Pump light, whereas excitation from the Signal port is referred to as the Auxiliary light. The thermal response strongly depends on the excitation direction because the corresponding optical-field distributions lead to different spatial distributions of optical absorption within the VO\(_2\)-covered coupling region.
\begin{figure}[H]
\centering
\includegraphics[width=\linewidth]{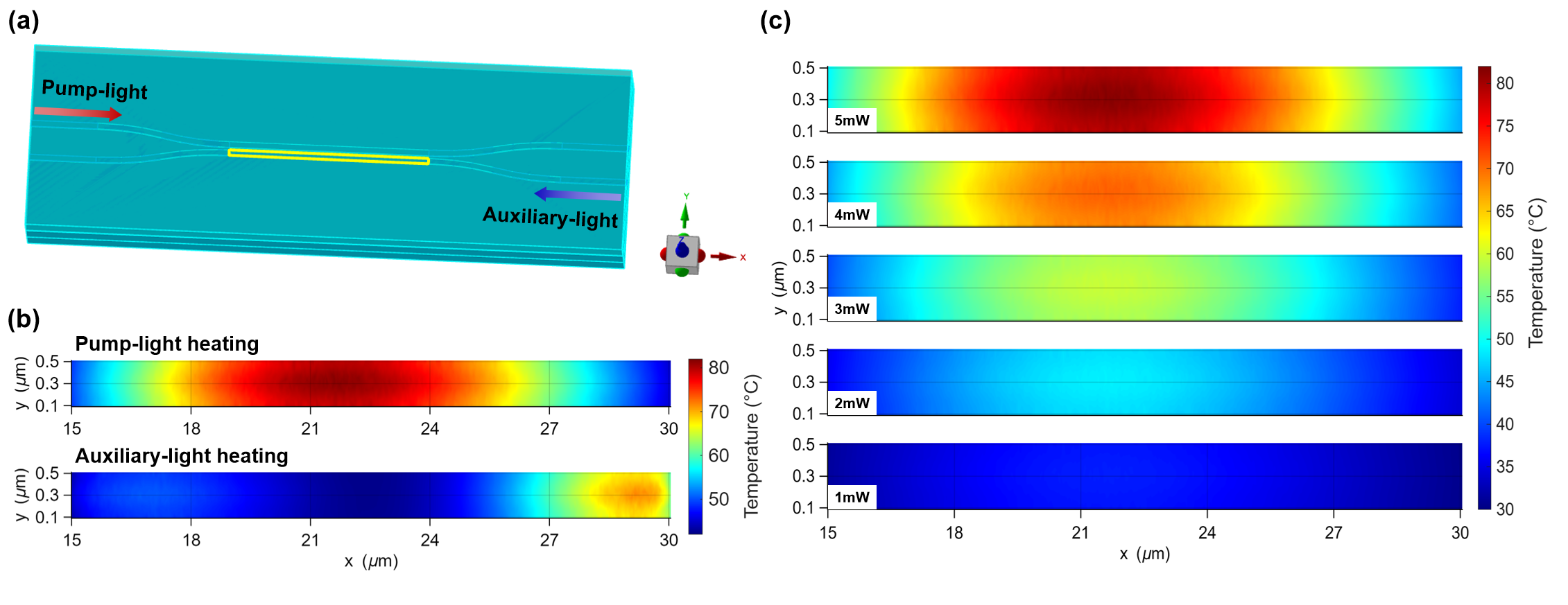}

\caption{Optical--thermal response of the VO\(_2\) layer. (a) Optical-pumping configuration used in the sequential FDTD--HEAT simulations. (b) Steady-state temperature distributions of the VO\(_2\) layer under Pump-light excitation from the Control port (upper) and Auxiliary-light excitation from the Signal port (lower). (c) Steady-state temperature distributions of the VO\(_2\) layer at discrete Pump-light powers from 1 to 5 mW.}
\label{Fig.S7}
\end{figure}

As shown in Fig. S7(b), Auxiliary-light excitation produces a spatially localized temperature rise near one end of the VO\(_2\) layer, while a substantial portion of the active region remains at a lower temperature. In contrast, Pump-light excitation produces a broader and more uniformly distributed temperature increase across the VO\(_2\) active region. For this comparison, the same incident optical power, VO\(_2\) state, device geometry, and thermal boundary conditions were used for both excitation configurations.

Since effective optical switching requires the temperature rise to extend over a sufficiently broad portion of the VO\(_2\)-covered interaction region rather than being confined to a localized hot spot, the Pump light launched from the Control port was selected to optically induce the VO\(_2\) insulator-to-metal transitiondistribution\cite{wong2019broadband,shibuya2020switching}.

After selecting the Control port as the optical pumping port, a series of independent steady-state thermal simulations was performed at discrete Pump-light powers of 1, 2, 3, 4, and 5 mW, while the device geometry and thermal boundary conditions were kept unchanged. The corresponding temperature distributions are shown in Fig. S7(c). At 1 mW, the optical heating is insufficient to raise the VO\(_2\) active region to the transition temperature. As the incident power increases, both the temperature and the spatial extent of the heated region increase progressively.

At an incident power of 5 mW, the temperature over a broad portion of the VO\(_2\) active region reaches or exceeds the transition temperature of approximately \(68^\circ\mathrm{C}\), providing the thermal condition required for optical switching\cite{shao2018recent,verleur1968optical,wang2025phase}. Therefore, a Pump-light power of 5 mW was adopted in the subsequent device simulations.

These results demonstrate that the thermal response of the VO\(_2\) layer is determined not only by the incident optical power but also by the spatial distribution of optical absorption. Compared with Auxiliary-light excitation, Pump-light excitation produces a broader heating profile across the active region and is therefore more suitable for optically inducing the VO\(_2\) phase transition.

\clearpage
\noindent \textbf{Supplementary Note 5 \\ Design and operation of the all-optical NOT gate}
\setlength{\parskip}{0.35\baselineskip}

In addition to the logic operations demonstrated in the main text, an all-optical NOT function was further implemented using a phase-controlled directional-coupler structure. As illustrated in Fig. S8(a), the device consists of a directional coupler with an additional \(90^\circ\) phase shifter introduced into the upper optical path\cite{delaney2020new,delaney2021nonvolatile,fang2022ultra}. A continuous auxiliary optical field is applied to the device and interferes with the input signal at the output port.

\begin{figure}[H]
\centering
\includegraphics[width=0.62\linewidth]{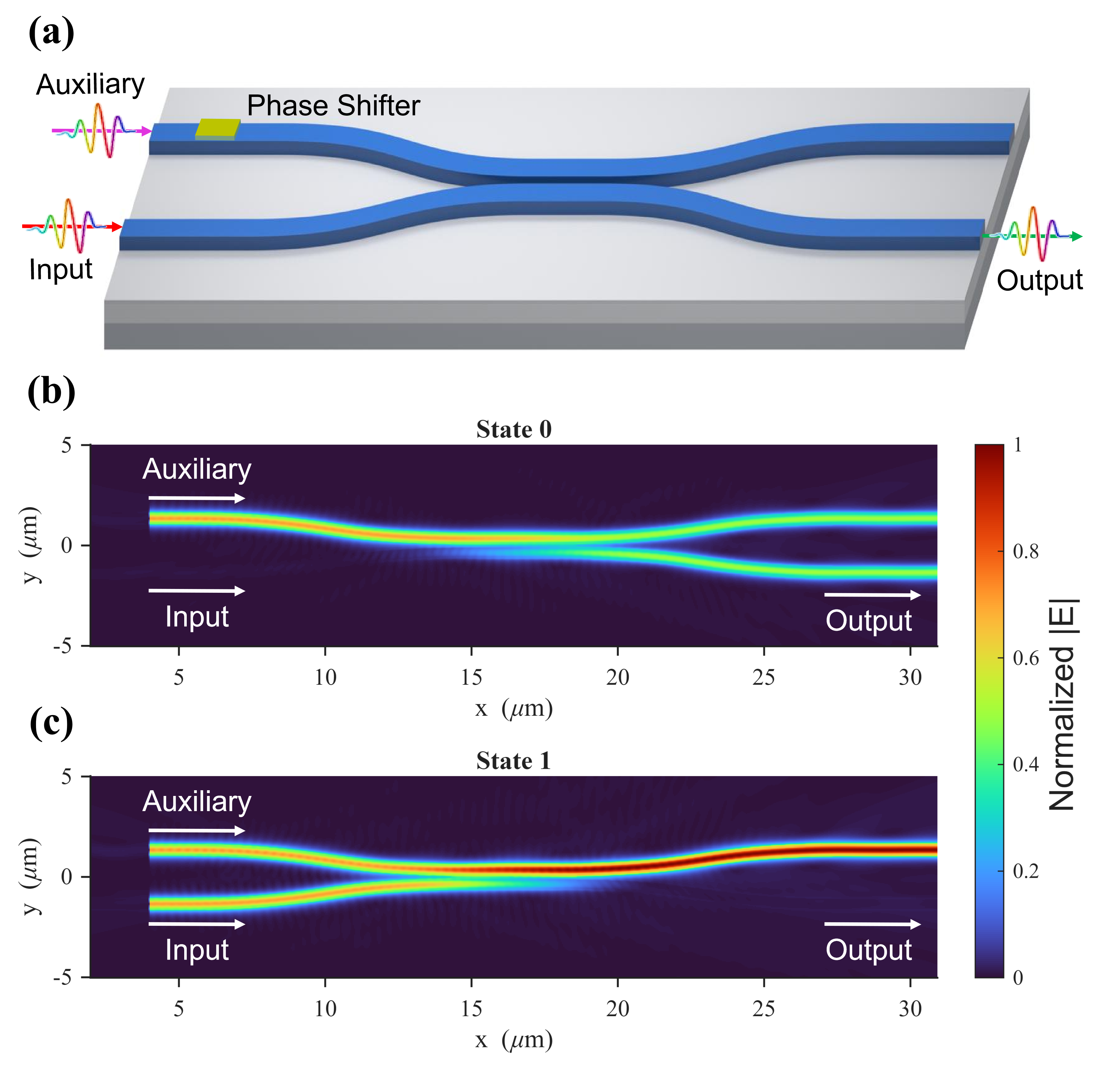}

\caption{Design and operation of the all-optical NOT gate. (a) Schematic of the NOT gate consisting of a directional coupler, a continuous auxiliary optical field, and a \(90^\circ\) phase shifter. (b,c) Simulated optical-field distributions for the input states of 0 and 1, respectively.}
\label{Fig.S8}
\end{figure}
The NOT operation is realized through phase-controlled interference between the auxiliary light and the input-dependent optical field. The \(90^\circ\) phase shift provides the required phase difference between the two optical paths, enabling control of the output intensity through constructive or destructive interference.

When the input signal is absent (\(Input=0\)), only the auxiliary optical field is present in the device, resulting in an output transmission of approximately 0.5. When the input signal is applied (\(Input=1\)), the additional optical field interferes with the auxiliary light, leading to destructive interference and suppression of the output optical power. Therefore, the device realizes the NOT-function behavior, where the presence of the input signal results in output extinction.

The simulated optical-field distributions for the two input states are shown in Fig. S8(b,c). The output optical intensity is preserved for the input-off state, whereas the output signal is effectively suppressed when the input signal is introduced.

This NOT operation provides a complementary logic function to the NOR, NAND, and XNOR gates demonstrated in the main text. By combining the NOT operation with these basic logic units, additional Boolean operations, including AND, OR, and XOR functions, can be constructed within the same all-optical computing platform\cite{wuttig2017phase,delaney2021nonvolatile,fang2022ultra,gong2024six,zhang2019broadband,rios2015integrated}.

\newpage
\FloatBarrier
\bibliographystyle{lpr-template/wileyNJD-Chicago-lastoo}
\bibliography{supp}